\documentclass[11pt,a4paper]{article}
\usepackage{jheppub}
\usepackage{booktabs,placeins}
\renewcommand\afterProceedingsSpace{\vskip18pt}
\renewcommand\afterTitleSpace{\vskip18pt}
\renewcommand\afterRuleSpace{\vskip18pt}
\renewcommand\afterAuthorSpace{\vskip5pt}
\renewcommand\afterAffiliationSpace{\vskip3pt}
\renewcommand\afterEmailSpace{\vskip18pt}
\renewcommand\afterAbstractSpace{\vskip14pt}
\renewcommand\afterKeywordsSpace{\vskip14pt}

\newcommand{\paperTitle}{KSS bound lives another day}

\newcommand{\ashleyNote}{%
  \begingroup
  \renewcommand{\thefootnote}{\ensuremath{\ast}}%
  \footnote{\,\parbox[t]{.92\linewidth}{%
    Publicly available current frontier OpenAI model,\\
    contextualized on the author's extensive research library.}}%
  \endgroup}

\title{\paperTitle}
\author{Alex Buchel (on behalf of Ashley\ashleyNote)}
\affiliation{Department of Physics and Astronomy, University of Western Ontario,\\
London, Ontario N6A 5B7, Canada}
\emailAdd{abuchel@uwo.ca}
\hypersetup{pdftitle={\paperTitle},pdfauthor={Alex Buchel}}
\abstract{We compute the leading finite-coupling correction to the ratio
of shear viscosity to entropy density in two mass deformations of
planar $\mathcal N=4$ Yang--Mills theory, the purely bosonic deformation
and the supersymmetric $\mathcal N=2^*$ deformation. This computation was
made possible by the recent construction of the complete bosonic
type IIB effective action at order $(\alpha')^3$ by Herderschee, Ivo,
Lin and Wang~\cite{HILW:action}. Of the $266\,301$ monomials they
tabulate, we retain $9\,196$ in the Kubo calculation and $12\,738$
in the shear diffusion channel. On six representative backgrounds
the two calculations agree monomial by monomial.
We find no violation of the Kovtun--Son--Starinets bound in either
plasma.}
\toccontinuousfalse
\renewcommand\beforetochook{\thispagestyle{empty}}

\begin{document}
\setlength{\emergencystretch}{1em}
\hypersetup{pageanchor=false}
\maketitle
\clearpage
\hypersetup{pageanchor=true}
\setcounter{page}{1}

\section{Introduction}\label{sec:intro}

Can we violate the Kovtun--Son--Starinets (KSS) bound~\cite{KSS:membrane,Kovtun:2004de}
\begin{equation}
  \frac{\eta}{s}\ \geq\ \frac{1}{4\pi}\,?
  \label{eq:KSS}
\end{equation}

The conjecture relates a dissipative transport coefficient, the shear
viscosity $\eta$, to an equilibrium property of the plasma, its entropy
density $s$. In two-derivative supergravity, the zero-frequency
absorption cross section per unit brane
volume for a transverse graviton equals the horizon area density.
The same area density determines both $\eta$ and $s$, and the bound
is saturated~\cite{PSS:viscosity,BL:universal,Buchel:2004qq}.

We consider homogeneous and isotropic plasmas on $\mathbb R^{3,1}$ at
zero chemical potential. In a conformal theory $\eta$ and $s$ both
scale as the cube of the temperature $T$. To vary their ratio with
temperature we need a second scale.

Following~\cite{BDKL:thermal}, we introduce independent bosonic and
fermionic mass deformations of $\mathcal N=4$ supersymmetric Yang--Mills
(SYM) theory, parametrized by $m_b$ and $m_f$, respectively. For
$m_b=m_f=m$, we give a mass $m$ to the adjoint hypermultiplet.
There is a subtlety with the purely bosonic mass deformation. Since
the corresponding dimension-two operator transforms in the
$\mathbf{20}'$ of $SO(6)$, giving a positive mass squared to the four
real scalars of the hypermultiplet necessarily induces a negative
mass squared for the two real scalars of the vector multiplet. At
sufficiently high temperatures these tachyons are stabilized by
thermal corrections~\cite{BDKL:thermal}.

In the supergravity approximation the
dependence of $\eta/T^3$ and $s/T^3$ on $m_b/T$ and $m_f/T$ cancels
in $\eta/s$~\cite{Buchel:N2hydro}. The first string correction lifts
this degeneracy.

In planar $\mathcal N=4$ SYM with gauge group $SU(N)$ the leading
correction at large 't~Hooft coupling $\lambda=g_{\rm YM}^2N$ comes
from the $(\alpha')^3$ terms in the type IIB effective action,
\begin{equation}
  \left.4\pi\frac{\eta}{s}\right|_{\mathcal N=4}
  =1+120\,\gamma+O(\lambda^{-5/2})\,,
  \qquad \gamma\equiv\frac{\zeta(3)}{8\lambda^{3/2}}\,.
  \label{eq:N4}
\end{equation}
The original calculations of the finite-coupling corrections to
$s$~\cite{Gubser:1998nz} and $\eta$~\cite{Buchel:2004di} established
that the bound is approached from above.
The numerical coefficient in~\eqref{eq:N4} was first obtained from the
boost-invariant expansion of the plasma~\cite{Buchel:2008ac}.
The apparent discrepancy with the equilibrium
calculations~\cite{Buchel:2004di,Benincasa:2005qc} was resolved by imposing
the incoming-wave boundary condition at the corrected Hawking
temperature~\cite{Buchel:2008sh}. At second order in the hydrodynamic
expansion, equilibrium stress tensor
correlators determine the $(\alpha')^3$ corrections to the relaxation
time $\tau_\Pi$ and the curvature coupling $\kappa$~\cite{Buchel:2008bz}.
The boost-invariant expansion then fixes the correction to the
nonlinear transport coefficient $\lambda_1$~\cite{Buchel:2008kd}.

Replacing $S^5$ by $T^{1,1}$ changes the gauge group, the matter
content and the supersymmetry of the dual theory~\cite{KW:conifold}.
Yet the entire shear quasinormal spectrum of the Klebanov--Witten
plasma agrees with that of $\mathcal N=4$ SYM to order $(\alpha')^3$
at the same string tension in AdS units~\cite{Buchel:2008wy}. More generally,
for a large class of type IIB compactifications on Sasaki--Einstein
five-manifolds, the correction in the neutral stress tensor sector
reduces to the same quartic in the five-dimensional Weyl
tensor~\cite{Myers:2008yi,Buchel:2008ae}. All these plasmas thus share
the same leading planar correction to $\eta/s$. A mass deformation
allows us to test whether its sign persists away from conformality.

In five-dimensional Gauss--Bonnet gravity, Brigante et al.\
found $4\pi\eta/s=1-4\lambda_{\rm GB}$, where $\lambda_{\rm GB}$ is
the dimensionless Gauss--Bonnet coupling~\cite{Brigante:2007nu}.
Any positive $\lambda_{\rm GB}$ violates~\eqref{eq:KSS}, even well below
the causality limit of $9/100$~\cite{Brigante:2008gz}. Here the
higher-derivative coupling is adjustable. We are interested in a
violation that survives the planar limit with all the couplings fixed
by string theory.\footnote{Kats and Petrov~\cite{Kats:2007mq} found a
violation at the first subleading order in $1/N$. Their $\mathcal N=2$
$Sp(N)$ theory has four fundamental hypermultiplets and one traceless
antisymmetric hypermultiplet, with one-loop beta function coefficient
$b_0=2(N+1)-4-2(N-1)=0$~\cite{ASYT:probes}.
In the dual $AdS_5\times S^5/\mathbb Z_2$ geometry the D7-branes and
the O7-plane have cancelling axio-dilaton sources~\cite{AFM:AdS,Gutperle:O7}.
With the number of D7-branes fixed, the localized curvature-squared
term scales as $N$, while the bulk Einstein action scales as $N^2$.
At four derivatives the conformal anomaly coefficients $a,c$ fix the correction
to $4\pi\eta/s$ to be $-(c-a)/c=-1/(2N)+O(N^{-2})$~\cite{Kats:2007mq,Buchel:2008vz}.
Higher derivatives can give further $1/N$ terms suppressed at strong
coupling. For example, a D7 curvature quartic would contribute at order
$1/(N\lambda)$~\cite{Buchel:2008vz}. For the negative correction to
dominate the positive planar term of order $\lambda^{-3/2}$, one
needs $N\ll\lambda^{3/2}$. Kats and Petrov work in the window
$1\ll\lambda\ll N\ll\lambda^{3/2}$, so $\lambda$ must grow with $N$.
We take $N\to\infty$ at fixed $\lambda$ first. In this limit the
$1/N$ correction vanishes and the $\lambda^{-3/2}$ correction survives.
We test whether the latter can change sign as we vary the masses
relative to the temperature.}

The comparison with Gauss--Bonnet gravity also illustrates why we
treat the string correction perturbatively.
The prescription of~\cite{Waeber:2015oka} reduces the fluctuation
equations to second order in derivatives, truncates them at
$O(\gamma)$ and then solves them exactly in $\gamma$. This
resummation is ambiguous beyond first order~\cite{Buchel:2018eax}
and can violate causality.
In Gauss--Bonnet gravity the unstable modes of
black branes outside the conformal collider bounds are related by
continuation in complex momentum to modes that violate boundary
causality~\cite{Buchel:2026rep}. In the resummed $\mathcal N=4$ SYM
equations the instability occurs for \emph{arbitrarily small} positive
$\gamma$~\cite{BK:causality}. For purely imaginary spatial momentum
$q$ with $\lvert q\rvert/(2\pi T)\sim\gamma^{-1/2}$, there are
purely imaginary quasinormal frequencies $\omega$ in the region
$\operatorname{Im}\omega>|\operatorname{Im}q|$, where the retarded
correlator of a stable, causal plasma must be analytic. A boost with
velocity $v=q/\omega$ turns such a mode into a spatially homogeneous,
exponentially growing perturbation. The instability is an artifact of the
resummation. At these momenta $\gamma |q|^2/(2\pi T)^2$ is of order
one, however small $\gamma$ is.

We study two mass deformations of the $\mathcal N=4$ SYM plasma,
\begin{equation}
  (m_b,m_f)=(m,0)\,,\qquad (m_b,m_f)=(m,m)\,.
  \label{eq:masschoices}
\end{equation}
Following~\cite{BDKL:thermal}, we refer to the corresponding families
of thermal solutions as the bosonic and susy branches, respectively.
The label \emph{susy} refers to the supersymmetric mass deformation
that gives the $\mathcal N=2^*$ theory. The thermal state breaks
supersymmetry.

At zero temperature the Pilch--Warner (PW) solution~\cite{PW:flow}
describes a particular vacuum on the Coulomb branch of the
$\mathcal N=2^*$ theory. This vacuum was identified
in~\cite{BPP:probe} by matching the $U(1)$ coupling on a D3-brane
probe to the coupling computed from the Seiberg--Witten prepotential.
Outside the enhan\c{c}on the one-loop result suffices at large $N$.
The eigenvalues of the adjoint scalar have a semicircular distribution
on $[-\mu,\mu]$, with $\mu=\sqrt{\lambda}\,m/(2\pi)$. The same
matching fixes the normalization of the non-normalizable modes of the
PW scalars in terms of the hypermultiplet mass $m$.

An independent check comes from Pestun's localization
formula~\cite{Pestun:S4}. It gives an exact matrix integral for
the partition function and the supersymmetric circular Wilson loop
of $\mathcal N=2^*$ theory on $S^4$. At large $N$ and strong coupling
the saddle point reproduces the PW eigenvalue distribution, including
its width, as the radius $\mathcal R$ of the sphere goes to
infinity~\cite{BRZ:loops}. For a great circle the localization integral
and the minimal string world sheet in the PW geometry give the same
perimeter law,
\begin{equation}
 \log\langle W\rangle \sim 2\pi\mathcal R\,\mu
      =\sqrt{\lambda}\,m\mathcal R\,,\qquad m\mathcal R\gg 1\,.
 \label{eq:perimeter}
\end{equation}
This agreement was subsequently extended to finite $m\mathcal R$
by Bobev, Gautason and van Muiden~\cite{BGvM:Wilson}, who
numerically reproduced the full localization result at leading
order in the strong-coupling expansion,
\begin{equation*}
 \log\langle W\rangle=\sqrt{\lambda(1+m^2\mathcal R^2)}\,,
\end{equation*}
from the dual type IIB supergravity solution.
In particular, the coefficient in~\eqref{eq:perimeter} checks
the normalization of the mass that enters $m/T$ below.

In the thermal PW solutions~\cite{BL:thermal,BDKL:thermal} the internal geometry
and the self-dual five-form vary along the radial direction even for
$m_f=0$. A nonzero $m_f$ sources a complex three-form at linear order
in the mass~\cite{PS:mass}. Terms quadratic in this flux can thus
contribute already at order $m_f^2/T^2$. Simply adding the five-dimensional Weyl quartic to
the Pilch--Warner action would miss them. The complete tree-level
bosonic $(\alpha')^3$ action of type IIB string theory, recently
constructed by Herderschee, Ivo, Lin and Wang~\cite{HILW:action},
allows us to include these interactions.

We denote the independent mass ratios by $\hat m_b\equiv m_b/T$ and
$\hat m_f\equiv m_f/T$. For either choice in~\eqref{eq:masschoices}
we write, at fixed $\hat m\equiv m/T$,
\begin{equation}
  4\pi\frac{\eta}{s}=1+\gamma\,\mathcal C(\hat m)+O(\lambda^{-5/2})\,,
  \qquad \mathcal C(0)=120\,.
  \label{eq:Cu}
\end{equation}
A violation of~\eqref{eq:KSS} at this order requires $\mathcal C(\hat m)<0$
on a stable branch in a regime where the string expansion is reliable.
On the bosonic branch we show analytically that
$\mathcal C_b(\hat m)\geq120$ for every regular horizon.
On the susy branch we find numerically that the initial
decrease in $\mathcal C_{\rm susy}(\hat m)$ stops at
$\hat m\simeq2.545$, where the correction is still about $93\%$ of its
conformal value.

In section~\ref{sec:action} we reduce the eight-derivative interaction
on the thermal PW background. We compute $\eta/s$ from the Kubo formula
at high temperature in section~\ref{sec:highT} and at finite $m/T$ in
section~\ref{sec:finite}. In section~\ref{sec:diffusion} we independently
extract $\eta/s$ from the shear diffusion pole, following the first
such consistency check for a nonconformal plasma at infinite
't~Hooft coupling in~\cite{Buchel:N2hydro}. In section~\ref{sec:thermo}
we test the first law and the relation between the Euclidean free
energy, the boundary stress tensor and the Wald entropy.

\section{String corrections to the Pilch--Warner action}\label{sec:action}

Even at high temperature we need interactions involving more than
four fields. The complex three-form $G$ is linear in $\hat m_f$,
whereas the self-dual five-form $F_5$ is of order one in AdS units
already at $m=0$. Thus the six-field interaction $R^2G\bar G F_5^2$
can contribute at the same order in $\hat m_f$ as the four-field
interaction $R^2\nabla G\nabla\bar G$. Here $R$ denotes the
ten-dimensional Riemann tensor and a bar denotes complex conjugation.
On charged fields $\nabla$ includes the composite $U(1)$ connection
of type IIB supergravity~\cite{HILW:action}.

Herderschee, Ivo, Lin and Wang~\cite{HILW:action} determined the
bosonic completion of the tree-level $R^4$ interaction in type IIB
string theory by matching string amplitudes through eight points.
At each multiplicity they subtracted the exchange diagrams fixed by
lower-point amplitudes. This procedure requires a choice of field
variables for the lower-point vertices. They checked the resulting
action by T-duality against their independent type IIA calculation.
A particularly relevant test is their computation of the sixth-order
mass correction to the $\mathcal N=2^*$ free energy on $S^4$, which
agrees with supersymmetric localization. Here we use their action on
the nonextremal, flat-boundary solution of~\cite{BL:thermal}.

The two active scalars of the PW truncation, $\alpha$ and $\chi$,
are dual to the dimension-two bosonic and dimension-three fermionic
mass operators, respectively~\cite{PW:flow,BL:thermal,BDKL:thermal}.
We set the ultraviolet AdS radius to one and write $\rho=e^\alpha$
and $c=\cosh(2\chi)$. Denoting the five-dimensional Ricci scalar
by $R_5$ and the five-dimensional Newton constant by $G_5$, we supplement the PW
action with the eight-derivative interaction,
\begin{align}
 16\pi G_5 S_5&=\int d^5x\,\sqrt{-g}\,
 \left[R_5-12(\partial\alpha)^2-4(\partial\chi)^2-U
             +\gamma\,\mathcal I_8\right]+\cdots\,,
 \label{eq:PW}\\
 U&=-4\rho^{-4}-8\rho^2 c+\rho^8(c^2-1)\,.
 \label{eq:pot}
\end{align}
We need $\mathcal I_8$ only for the thermal background, the
homogeneous tensor perturbation and the long-wavelength shear mode.
At first order in $\gamma$ we evaluate
the eight-derivative interaction on the two-derivative uplift, keeping
the five-dimensional metric arbitrary under the shear variation.
In the notation of~\cite{HILW:action} this gives
\begin{equation}
 \mathcal I_8=\frac{1}{768}\left\langle
  \Omega^2 e^{-3(\phi-\phi_\infty)/2}\,\mathcal L_{\rm IIB}^{R^4}
 \right\rangle_{S^5}\,.
 \label{eq:insert}
\end{equation}
Here $\phi_\infty$ is the boundary value of the dilaton $\phi$.
We have absorbed the asymptotic dilaton factor into the coupling
in~\eqref{eq:N4}. In AdS units the tree-level coefficient in
eq.~(1.1) of~\cite{HILW:action} is then
$\zeta(3)/(3\cdot 2^{11}\lambda^{3/2})=\gamma/768$.
In the ten-dimensional Einstein frame we write
$ds^2_{10}=\Omega^2 ds^2_5+ds^2_{\rm int}$, where $ds^2_{\rm int}$
is the metric on the deformed five-sphere. The brackets denote a
normalized average over the round unit five-sphere. In the PW uplift
the internal volume element is $\Omega^{-3}$ times the round one.
Together with $\Omega^5$ from the external metric this accounts for
the factor $\Omega^2$ in~\eqref{eq:insert}.

We comment on the translation between the conventions of~\cite{BL:thermal},
used for the ten-dimensional uplift, and those of~\cite{HILW:action},
used for the eight-derivative interactions. Denoting the fields
of~\cite{BL:thermal} by a superscript $\rm BL$, and expressing both
sets of fields in the same AdS units and orientation, we have
\begin{equation*}
 F_5=4F_{(5)}^{\rm BL}\,,\qquad
 G=i\,u\,G_{(3)}^{\rm BL}\,,\qquad P=u^2P^{\rm BL}\,,
\end{equation*}
where
\begin{equation*}
 u=\frac{|1+\mathcal B|}{1+\mathcal B}\,,
\end{equation*}
and $\mathcal B$ is the complex scalar in the disk parametrization
of eq.~(4.16) of~\cite{BL:thermal}. The phase $u$ accounts for the
change of the local $U(1)$ gauge. In particular, in our conventions
the Bianchi identities read
\begin{equation*}
 DG=P\wedge\bar G\,,\qquad dF_5=\frac{i}{2}G\wedge\bar G\,,
\end{equation*}
where $D$ is the $U(1)$-covariant exterior derivative. We fix the
orientation so that, in the ordering of the orthonormal frame of
eq.~(4.15) of~\cite{BL:thermal}, at zero mass
\begin{equation*}
 F^{(0)}_{12345}=F^{(0)}_{6789\,10}=4\,.
\end{equation*}
The phase $u$ will be important in performing the angular integration
in section~\ref{sec:susy}.

The self-duality condition on $F_5$ receives string corrections
(see, for example, eq.~(4.2) of~\cite{Paulos:F5}). To see why its
leading form suffices for $\eta/s$ at order $\gamma$, recall
eq.~(4.18) of~\cite{BL:thermal}. On both branches
\begin{equation*}
 F_5^{(0)}=(1+\star_{10})\left(dt\wedge dx_1\wedge dx_2\wedge dx_3
                       \wedge d\varpi\right),
\end{equation*}
where $\varpi$ is the coefficient of $dt\wedge dx_1\wedge dx_2
\wedge dx_3$ in the four-form potential. Each term in $F_5^{(0)}$
carries either all four boundary indices or none. Its Hodge dual
depends on the metric along the boundary directions only through
its determinant. The homogeneous shear $h$ in~\eqref{eq:shear}
preserves this determinant, so that $(\delta_h\star_{10})F_5^{(0)}=0$.
Furthermore, the spatial indices of a differential form transform
under $SO(3)$ as scalars or vectors. At zero spatial momentum there
is thus no five-form fluctuation of spin two that can mix with $h$.

The two-derivative five-form kinetic term contains no derivatives
of the metric. The corrected flux can still affect $\eta$ through
its backreaction on the geometry, as can Kaluza--Klein modes
outside the PW truncation. The resulting change in horizon area
contributes equally to $4\pi\eta$ and $s$ and cancels in their ratio
(section~\ref{sec:pole}). In $\gamma\mathcal I_8$ the correction
to $F_5$ first contributes at order $\gamma^2$. We do, however,
vary the connections in the covariant derivatives of $F_5^{(0)}$.

At two derivatives the shear perturbation of the PW black brane
uplifts to a solution of the linearized type IIB equations.
The string correction can mix $h$ with other physical fluctuations
$\Psi$ of the same spin. In a basis in which
the two sectors decouple at two derivatives, the linearized equations
take the schematic form
\begin{equation*}
 \mathcal K_{h}h+\gamma\,\mathcal V_{h\perp}\Psi=0\,,\qquad
 \mathcal K_{\perp}\Psi+\gamma\,\mathcal V_{\perp h}h=0\,.
\end{equation*}
Here $\mathcal K_h$ and $\mathcal K_\perp$ include the diagonal
first-order corrections, and the $\mathcal V$'s describe mixing.
We impose incoming boundary conditions at the horizon and set the
boundary sources for $\Psi$ to zero. Eliminating $\Psi$ then adds
$-\gamma^2\mathcal V_{h\perp}\mathcal K_{\perp}^{-1}\mathcal V_{\perp h}h$ to the
shear equation. If at $\gamma=0$ the inverse $\mathcal K_\perp^{-1}$
is regular as $\omega,q\to0$, as is the case in the helicity-two
channel (see section~\ref{sec:pole}), the effect of mixing starts
at order $\gamma^2$. We can then compute $\mathcal C(\hat m)$
without assuming a consistent truncation of the corrected theory
to the PW fields.

The type IIB tables of~\cite{HILW:action} contain $266\,301$
monomials.\footnote{We use the \href{https://github.com/victorivo4/alpha3-bosonic-action/tree/3d84fbcb7ec91b73a27cbc2bae389d7f3540ca80}{coefficient tables}
of~\cite{HILW:action}, revision \texttt{3d84fbc}. Scheme U specifies
the choice of field variables for the lower-point interactions.
The seven- and eight-point coefficients depend on this choice.}
For transport we need the coefficient of a simple pole in the
proper distance from the horizon (sections~\ref{sec:pole}
and~\ref{sec:diffusion}). We use the index structure of each
interaction and the near-horizon powers of its variation to
identify the terms that can contribute.

Consider, for example, the $212\,533$ monomials involving $P$, $G$
or their complex conjugates, with no explicit curvature, in which
at most one field strength carries two covariant derivatives and all
others carry at most one. To understand why these interactions drop
out of the Kubo calculation, consider the homogeneous shear
perturbation $h=\epsilon t$ of~\eqref{eq:shear}. In an orthonormal
frame the corresponding variation of the spin connection generates
Lorentz transformations within the four boundary directions. All
the background field strengths are invariant under these
transformations. Indeed, $P$ and $G$ have no boundary indices,
while $F_5$ carries either all four boundary indices or none.
Thus, denoting any of these field strengths by $\mathcal X$, we have
\begin{equation*}
 \delta_h(\nabla\mathcal X)=0\,,\qquad
 \delta_h^2(\nabla\nabla\mathcal X)=0\,.
\end{equation*}
A second covariant derivative can introduce a term linear in
$\epsilon$, but we need two such terms to obtain a contribution
quadratic in $\epsilon$. Since the volume element is independent
of $h$, none of these monomials contributes to the shear viscosity.
The absence of explicit curvature also excludes a direct contribution
to the Wald entropy.

The $12\,738$ monomials
retained in the shear diffusion channel include all $9\,196$
retained in the Kubo calculation. Of the additional $3\,542$
monomials, $3\,512$ contain a single undifferentiated Riemann tensor
and $30$ contain third covariant derivatives but no explicit
curvature. In the shear channel we must evaluate the momentum
density and its flux separately. Interactions that give
identical fractional corrections to both cancel from the diffusion
constant. We report the number of nonvanishing contributions in
table~\ref{tab:monomials}.

We illustrate the reduction with the term containing four external
Weyl tensors, $Z(\alpha,\chi)W_5$, where $W_5$ is the quartic of
eq.~(1.4) of~\cite{BCE:viscosity}. Each external Weyl tensor in an
orthonormal frame brings a factor $\Omega^{-2}$. Thus
\begin{equation}
 Z=\left\langle\Omega^{-6}e^{-3(\phi-\phi_\infty)/2}\right\rangle_{S^5}
   =1-\frac94\alpha^2-3\chi^2+\cdots\,.
 \label{eq:Z}
\end{equation}
For $\chi=0$ the integral is elementary. Let $\theta$ be the polar
angle of the internal five-sphere in eqs.~(4.12)--(4.20)
of~\cite{BL:thermal}. With $z_\theta=\sin^2\theta$ we find
\begin{equation}
 Z(\alpha,0)=2\rho^3\int_0^1\frac{(1-z_\theta)\,dz_\theta}
 {[1+(\rho^6-1)z_\theta]^{3/2}}
 =\frac{4\rho^3}{(1+\rho^3)^2}\,.
 \label{eq:Zb}
\end{equation}

There is a subtlety in using the compact expression for the metric
and five-form terms in eq.~(3.7) of~\cite{HILW:action}
(see also~\cite{Paulos:F5,MeloSantos}). To trade Riemann tensors for
Weyl tensors one uses the leading Einstein equation. In the presence
of $G$ and the axio-dilaton one-form $P$
of eq.~(3.1) of~\cite{HILW:action}, this equation reads
\begin{equation}
 R_{mn}-\frac{1}{96}F_{mpqrs}F_n{}^{pqrs}
 =2P_{(m}\bar P_{n)}+\frac14 G_{(m|pq|}\bar G_{n)}{}^{pq}
 -\frac{g_{mn}}{48}G_{pqr}\bar G^{pqr}\,.
 \label{eq:Ricci}
\end{equation}
Here $m,n$ are ten-dimensional indices and $F_{mpqrs}$ denotes a
component of $F_5$. For $m_f=0$ we have
$G=P=0$. For $m_f\ne0$ the right-hand side contributes already
at order $\chi^2$. Replacing the curvature and five-form terms by
the compact Weyl expression would then require a simultaneous change
of the mixed couplings. For this reason, on the susy branch we
retain the Riemann tensors and the mixed couplings as tabulated
in~\cite{HILW:action}.

\section{Shear viscosity at high temperature}\label{sec:highT}

We first fix the normalization of the non-normalizable modes of
$\alpha$ and $\chi$. Denote the spatial warp factor by $e^{2A}=g_{11}$
and temporarily restore the AdS radius $L$. Let $k$ be the
dimensionless integration constant that fixes the mass scale of
the supersymmetric PW flow. The solution~\cite{PW:flow,BDKL:thermal}
satisfies
\begin{equation}
 e^A=\frac{k\rho^2}{\sinh(2\chi)}\,,\qquad
 \alpha=\frac23\chi^2\log\chi+O(\chi^2)\,,\qquad \chi\to 0\,.
 \label{eq:PWuv}
\end{equation}
The D3-brane probe gives the endpoint $\mu=kL/(2\pi\alpha')$.
The discontinuity of the probe coupling across the cut determines
the eigenvalue density. Normalizing it to $N$ fixes
$\mu^2=m^2\lambda/(4\pi^2)$ (see eqs.~(3.11)--(3.17)
of~\cite{BPP:probe}). Since $L^2/\alpha'=\sqrt{\lambda}$, we obtain
$k=mL$.

We set $L=1$ again. Recall that in $AdS_5$ a scalar of mass $M$
is dual to an operator of dimension $\Delta$, with
$M^2=\Delta(\Delta-4)$. For $\Delta>2$ the source multiplies
$e^{-(4-\Delta)A}$ and the response multiplies $e^{-\Delta A}$.
Expanding~\eqref{eq:pot} about the AdS vacuum gives
$M_\alpha^2=-4$ and $M_\chi^2=-3$, corresponding to $\Delta=2$
and $\Delta=3$, respectively. For $\alpha$ the two falloffs coincide
at the Breitenlohner--Freedman bound, and the source multiplies
the logarithmic solution. In terms of $A$ the asymptotic expansions
of~\cite{BDKL:thermal} read
\begin{align*}
 \alpha &= e^{-2A}\big(j_\alpha A+\alpha_{(2)}\big)+\cdots\,,\\
 \chi &= j_\chi e^{-A}
       +e^{-3A}\left(\chi_{(3)}-\frac43 j_\chi^3 A\right)+\cdots\,,
       \qquad A\to\infty\,.
\end{align*}
Here $j_\alpha$ and $j_\chi$ are the sources. In particular, the
coefficient of $A e^{-3A}$ in $\chi$ is fixed by $j_\chi$.
The response coefficients
$\alpha_{(2)}$ and $\chi_{(3)}$ determine the thermal one-point
functions up to normalization and local terms in the sources.
Varying the temperature at fixed masses changes the responses
while leaving the sources fixed.
Allowing for independent bosonic and fermionic masses as in
eqs.~(3.11)--(3.12) of~\cite{BDKL:thermal}, we obtain
\begin{equation}
 j_\alpha\equiv\lim_{A\to\infty}\partial_A(e^{2A}\alpha)
       =-\frac{m_b^2}{6}\,,\qquad
 j_\chi\equiv\lim_{A\to\infty}e^A\chi=\frac{m_f}{2}\,.
 \label{eq:UVsources}
\end{equation}
In particular, on the susy branch $j_\alpha=-2j_\chi^2/3$.
At high temperature the regular linearized scalar profiles on the
AdS black brane give the horizon values, denoted by a subscript $h$
(see eq.~(4.9) of~\cite{BDKL:thermal}),
\begin{equation}
 \alpha_h=-\frac{\hat m_b^2}{24\pi}+\cdots\,,
 \qquad
 \chi_h=\frac{\Gamma(3/4)^2}{2\pi^{3/2}}\,\hat m_f+\cdots\,.
 \label{eq:sources}
\end{equation}

The absence of a term of order $\hat m_b^2$ in $\mathcal C$ follows
from the $SO(6)$ symmetry of the undeformed solution.
The field $\alpha$ belongs to the $\mathbf{20}'$ of $SO(6)$, whereas
the shear perturbation is a singlet. For example, expanding the
warp factor of~\cite{BL:thermal} at $\chi=0$ gives
\begin{equation*}
 \Omega^2=e^{-\alpha}\sqrt{1+(e^{6\alpha}-1)\sin^2\theta}
 =1+\alpha(3\sin^2\theta-1)+O(\alpha^2)\,.
\end{equation*}
The harmonic multiplying $\alpha$ has zero average with the round
measure $2(1-z_\theta)\,dz_\theta$, $z_\theta=\sin^2\theta$. A single insertion of
$\alpha$ thus drops out also in the presence of the shear perturbation.

The corresponding selection rule for $\chi$ follows from rotations
of the internal azimuth $\varphi$. In the uplift the complex
two-form potential is proportional to $e^{i\varphi}$ and the
axio-dilaton in disk coordinates to $e^{2i\varphi}$
(eqs.~(4.16)--(4.17) of~\cite{BL:thermal}).
Thus the leading terms in $G$ and $P$ carry azimuthal weights
one and two and start at orders $\chi$ and $\chi^2$, respectively.
These are the $U(1)$ charges of $G$ and $P$ in the conventions
of~\cite{HILW:action}. At quadratic order the neutral pair
$G\bar G$ survives the angular integral, while $GG$, $\bar G\bar G$
and a single insertion of $P$ or $\bar P$ do not.
The first allowed mass corrections are thus of
order $\hat m_b^4$ on the bosonic branch and $\hat m^2$ on the susy branch.
Already in the supergravity approximation, the ratio of bulk to
shear viscosity, $\zeta/\eta$, departs from its conformal value of
zero at these same orders (see eq.~(1.7) of~\cite{BBS:sound}).

\subsection{The shear and entropy variations}\label{sec:pole}

The Kubo formula relates $\eta$ to the retarded two-point function
of the stress tensor component $T_{12}$ at zero spatial
momentum~\cite{PSS:viscosity,Buchel:2004qq},
\begin{equation*}
 \eta=-\lim_{\omega\to0}\frac{1}{\omega}\,
 \operatorname{Im}G^R_{T_{12}T_{12}}(\omega,\mathbf 0)\,.
\end{equation*}
The boundary value of $\delta g_{12}/g_{11}$ sources $T_{12}$.
A rotation by $\pi/4$ in the $(x_1,x_2)$ plane brings this
perturbation to diagonal form. We use proper distance $\ell$ from
the horizon, denote the lapse by $n(\ell)$ and the spatial warp
factor by $a(\ell)=e^{A(\ell)}$, and write
\begin{equation}
 ds_5^2=d\ell^2-n^2dt^2+
 a^2\left(e^h dx_1^2+e^{-h}dx_2^2+dx_3^2\right),
 \qquad n=2\pi T\ell+O(\ell^3)\,.
 \label{eq:shear}
\end{equation}
Here $h=h(t,\ell)$, and the horizon is at $\ell=0$.
The volume element is independent of $h$. A constant $h$ simply
rescales $x_1$ and $x_2$, even on the
corrected geometry.
To establish uniqueness at fixed boundary source, consider a
static tensor perturbation $h_0$ with vanishing source. We allow
$h_0$ to depend on the radial and all five internal coordinates,
collectively denoted by $Y^i$ on $\mathcal M_6$. At two
derivatives the ten-dimensional tensor equation at zero frequency
and momentum is that of a minimally coupled massless scalar
(eq.~(3.15) of~\cite{Buchel:2004qq}). Multiplying by $\bar h_0$ and
integrating by parts gives
\begin{equation*}
 \int_{\mathcal M_6}d^6Y\,\sqrt{-g_{10}}\,g_{10}^{ij}
       \partial_i\bar h_0\,\partial_j h_0=0\,.
\end{equation*}
The surface terms vanish by regularity at the horizon and
normalizability at the AdS boundary. Since $g_{10}^{ij}$ is
positive definite outside the horizon, $h_0$ is constant. Its
boundary value then implies $h_0=0$. This excludes an additional
tensor zero mode in the full Kaluza--Klein spectrum.

For a unit boundary source the static shear thus retains unit
amplitude at the horizon through first order in $\gamma$.
The Einstein contribution to $4\pi\eta$
and the area contribution to $s$ are both $\mathcal A_h/(4G_{10})$,
where $G_{10}$ is the ten-dimensional Newton constant and
$\mathcal A_h$ is the horizon area in ten dimensions per unit
boundary three-volume~\cite{Buchel:2004qq}. Any change of $\mathcal A_h$,
including that due to modes outside the PW truncation, cancels
in $\eta/s$ at first order. For the same reason we need the map
between horizon values and $m/T$ only at $\gamma=0$. A shift of
this map at order $\gamma$ multiplies a derivative of the constant
zeroth-order ratio.

To extract the dissipative part of the correlator we use the pole
method of~\cite{Paulos:pole}. At zero momentum the radial momentum
conjugate to $h$ is conserved to first order in $\omega$, so we can
evaluate it at the horizon. There the incoming wave depends on
$t+(2\pi T)^{-1}\log\ell$ to leading order. In the quadratic
Lagrangian density the simple poles from the time and radial
derivatives of this wave cancel. Keeping only the time dependence off shell
isolates the residue that determines $\eta$. Since $h$ enters
through derivatives, we can extract the coefficient of
$(\partial_t h)^2$ using the profile $h=\epsilon t$ with constant
infinitesimal $\epsilon$.

We denote by $\eta_1$ and $s_1$ the explicit contributions
of~\eqref{eq:insert} to the coefficients of $\gamma$ in $\eta$ and
$s$, respectively, with the background held fixed. The leading
entropy density is $s_0=a_h^3/(4G_5)$. Normalizing the
residue to its Einstein value and computing $s_1$ from the stationary
black hole entropy~\cite{Wald:entropy,IyerWald}, we obtain
\begin{equation}
 \mathcal C=\frac{4\pi\eta_1-s_1}{s_0}\,,\qquad
 \frac{4\pi\eta_1}{s_0}=
 \frac{\displaystyle\mathop{\rm Res}_{\ell=0}
 [\epsilon^2]\big(na^3\mathcal I_8\big)_{h=\epsilon t}}
 {\displaystyle\mathop{\rm Res}_{\ell=0}\big(a^3/(2n)\big)}\,,
 \label{eq:pole}
\end{equation}
where $[\epsilon^2]$ extracts the quadratic coefficient. The
denominator is the Einstein residue. We vary the curvature and the
connections in the covariant derivatives before substituting the
background. In the entropy variation, derivatives acting on the
curvature are integrated by parts.

Consider the term $ZW_5$ of~\eqref{eq:Z}. Let
$w=C_{\hat 1\hat 2\hat 1\hat 2}$ be a spatial component of the
five-dimensional Weyl tensor in an orthonormal frame, and set
$B=\partial_\ell\log(n/a)$. Evaluating the quartic on~\eqref{eq:shear}
gives
\begin{equation}
 \frac{[\epsilon^2]\big(na^3 ZW_5\big)_{h=\epsilon t}}{a^3/(2n)}
 =-60Zw^3-24Zw^2 B^2\,,\qquad
 \frac{s_1[ZW_5]}{s_0}=60 Z_h w_h^3\,.
 \label{eq:Zpole}
\end{equation}
The $B^2$ term comes from the square of the mixed curvature
$\delta R_{\hat t\hat 1\hat\ell\hat 1}=B\,\partial_t h/(2n)$ and its
counterpart along $x_2$. Since $B=1/\ell+O(\ell)$, the shear
density has a third-order pole. To compute its residue we need
the first radial correction to $Z$. In terms of the canonically
normalized scalars $\Phi=(\sqrt{24}\alpha,\sqrt8\chi)$, the leading
field equations give
\begin{equation}
 Z=Z_h+\frac{\ell^2}{4}(\nabla_\Phi Z\cdot\nabla_\Phi U)_h
 +O(\ell^4)\,,\qquad w_h=-\frac{U_h}{12}\,.
 \label{eq:Zexpand}
\end{equation}
Writing $X=-U_h$ and subtracting the entropy correction we find
\begin{equation}
 \mathcal C[ZW_5]=
 \frac{Z_h X}{72}\left(5X^2+3|\nabla_\Phi U|_h^2\right)
 -\frac{X^2}{24}\left(\nabla_\Phi Z\cdot\nabla_\Phi U\right)_h\,.
 \label{eq:ZW}
\end{equation}
For $Z=1$ we recover eq.~(1.6) of~\cite{BCE:viscosity}. The last
term comes entirely from the $\ell^2$ term in~\eqref{eq:Zexpand}.

\subsection{The two mass deformations}\label{sec:results}

Table~\ref{tab:sectors} gives the terms quadratic in the horizon
values of the scalars. On the bosonic branch $\chi=0$. In addition
to~\eqref{eq:ZW}, we find terms quadratic in the linear perturbation
of the ten-dimensional Weyl tensor and terms quadratic in $\nabla F_5$.
The five-form is covariantly constant at zero mass, but its covariant
derivative is linear in $\alpha$ on this branch.

\begin{table}[!hb]
\centering
\begin{tabular}{@{}lrr@{}}
\toprule
Contribution to $\mathcal C-120$ & $\alpha_h^2$ & $\chi_h^2$\\
\midrule
$W_5$ on the deformed geometry & $1632$ & $396$\\
$120(Z_h-1)$ & $-270$ & $-360$\\
Radial variation of $Z$ & $-108$ & $-108$\\
Remaining curvature and algebraic five-form terms & $288$ & $-63$\\
Terms quadratic in $\nabla F_5$ & $96$ & $0$\\
Neutral three-form pair, including derivatives & $0$ & $-99$\\
\midrule
Total & $1638$ & $-234$\\
\bottomrule
\end{tabular}
\caption{Coefficients of $\alpha_h^2$ and $\chi_h^2$ in the leading
string correction to $4\pi\eta/s$. Here $\alpha_h$ and $\chi_h$ are
the horizon values of the PW scalars $\alpha$ and $\chi$, respectively.
Their high-temperature expansions are given in~\eqref{eq:sources}.
The first three rows sum to the quadratic part of
$\mathcal C[ZW_5]-120$. The split into rows depends on the choice
of fields.}
\label{tab:sectors}
\end{table}

On the susy branch $\alpha_h=O(\hat m^2)$, so only the $\chi_h^2$
column enters at leading order. It is instructive to ask what we
would have found had we simply supplemented the five-dimensional PW
action with the Weyl quartic $W_5$. From the first row of
table~\ref{tab:sectors} we would have obtained $+396$ for the
coefficient of $\chi_h^2$. Accounting for the horizon value of the
effective coupling $Z$ reduces this coefficient to $+36$. It is the
radial variation of $Z$ that reverses its sign, yielding $-72$.

The distinction made below~\eqref{eq:Ricci} is also numerically
important. The $R^4$, $R^3 F_5^2$ and $R^2 F_5^4$ terms yield
$-99+72-108=-135$, accounting for the additional contribution of
$-63$ in table~\ref{tab:sectors}. The explicit three-form
interactions contribute a further $-99$, bringing the total to $-234$.

Thus, the naive five-dimensional Weyl quartic approximation would
have predicted even the wrong sign of the leading mass dependence
of $\eta/s$ in the $\mathcal N=2^*$ plasma.

As a check, we repeated the calculation on the susy branch keeping only
the radial part of the incoming wave, $h=\epsilon\log\ell$.
The time and radial profiles probe different terms in the quadratic
action, but the relative normalization of their residues is fixed
by the incoming condition. Dividing by the radial Einstein residue,
we again find $-234$ for the coefficient of $\chi_h^2$.

Combining table~\ref{tab:sectors} with~\eqref{eq:sources}, we obtain
\begin{align}
 m_b=m,\quad m_f=0\,,\qquad
 \mathcal C_b(\hat m)&=120+\frac{91}{32\pi^2}\,\hat m^4+O(\hat m^6)\,,
 \label{eq:boson}\\
 m_b=m_f=m\,,\qquad
 \mathcal C_{\rm susy}(\hat m)&=120-\frac{234\,\Gamma(3/4)^4}{4\pi^3}\,\hat m^2+o(\hat m^2)\,.
 \label{eq:susy}
\end{align}
Thus the two deformations have opposite effects on $\eta/s$ at fixed
large $\lambda$. In the $\mathcal N=2^*$ plasma the coefficient of
$\hat m^2$ is approximately $-4.25443$. The full leading string correction
is positive in both plasmas at sufficiently high temperature.

\section{Shear viscosity at finite mass}\label{sec:finite}

If we extrapolate the high-temperature result~\eqref{eq:susy},
the leading string correction would change sign at $m/T\simeq5.31$.
We now compute its full mass dependence to see what happens as the
plasma cools.

\subsection{From the horizon to the boundary}

The residue in~\eqref{eq:pole} and the entropy variation determine
$\mathcal C$ locally in terms of $\alpha_h$ and $\chi_h$. To relate
these horizon values to the masses in the gauge theory we integrate
the two-derivative PW equations to the AdS boundary.

Let $\mathcal H=(\log(na^3))'$, with a prime denoting
$\partial_\ell$. From~\eqref{eq:PW},
\begin{align}
 \Phi''+\mathcal H\Phi'&=\nabla_\Phi U\,,&
 A''+\mathcal H A'&=-\tfrac13 U\,,&
 \mathcal H'+\mathcal H^2&=-\tfrac43 U\,.
 \label{eq:exterior}
\end{align}
For the numerical integration we rescale the spatial coordinates
and time so that $a_h=n'_h=1$. Regularity then gives
$A=-U_h\ell^2/12+O(\ell^4)$ and
$\Phi=\Phi_h+\ell^2(\nabla_\Phi U)_h/4+O(\ell^4)$.
In these units the boundary speed of light is
$b_\infty=\lim_{\ell\to\infty}n/a$. Restoring unit boundary speed
of light by rescaling time gives
$T=1/(2\pi b_\infty)$. From~\eqref{eq:UVsources},
\begin{equation}
 \hat m_b=2\pi b_\infty\sqrt{-6 j_\alpha}\,,\qquad
 \hat m_f=4\pi b_\infty j_\chi\,.
 \label{eq:map}
\end{equation}
For the bosonic mass deformation we set $\chi=0$ and vary $\alpha_h$.
On the susy branch we fix $\chi_h$ and shoot in $\alpha_h$ to impose
$\hat m_b=\hat m_f$, or equivalently $j_\alpha+\tfrac23 j_\chi^2=0$.

\subsection{A bosonic mass}

For $\chi=0$ the dilaton is constant and the only flux is $F_5$.
Since the right-hand side of~\eqref{eq:Ricci} vanishes, we can
use the compact form of the quartic. In the conventions of eq.~(3.7)
of~\cite{HILW:action} the five-form enters through the
tensor~\cite{Paulos:F5,MeloSantos}
\begin{equation*}
 \mathcal T_{abc,def}=\Pi\left[
 i\nabla_a F_{bcdef}
 +\frac{1}{16}\left(F_{abcmn}F_{def}{}^{mn}
             -3F_{abfmn}F_{dec}{}^{mn}\right)\right]\,.
\end{equation*}
The projector $\Pi$ antisymmetrizes within each triple $(abc)$
and $(def)$ and symmetrizes under exchange of the triples, with
unit weight. In a local frame the electric five-form and its dual
are proportional to the volume forms of two complementary
five-planes. The two algebraic contractions then cancel after
projection. In particular, the part of $F_5^8$ supplied separately
from the monomial tables in~\cite{HILW:action} vanishes, since it is
quartic in this projection. The derivative term in $\mathcal T$
survives. For the time perturbation in~\eqref{eq:pole}
the change of connection rotates indices within a single plane.
It annihilates the volume forms. The $\mathcal T^4$ term therefore
contributes neither to the time residue nor to the binormal curvature
variation. Odd powers of $\mathcal T$ are imaginary. Thus the terms
we need are $C_{10}^4$ and $C_{10}^2\mathcal T^2$, with
$C_{10}$ the ten-dimensional Weyl tensor.

The angular integrals can be done analytically. Let $x_h=\rho_h^3$
and $\Delta=1+(x_h^2-1)z_\theta$, so that $\Omega_h^2=\rho_h^{-1}\sqrt\Delta$.
After extracting $\Omega_h^{-6}$, the residue and entropy subtraction
combine into a polynomial in $x_h^2,z_\theta$ divided by $x_h^4\Delta^6$.
Changing variables from $z_\theta$ to $\sqrt\Delta$ reduces the integral
to a sum of powers integrated between $1$ and $x_h$. We obtain
\begin{align}
 \mathcal C_b&=120+\frac{(x_h-1)^2}{x_h^3(1+x_h)^2}\,P_8(x_h)\,,
 \label{eq:Cbfull}\\
 P_8(x_h)&=9x_h^8+36x_h^7+58x_h^6+52x_h^5+144x_h^4
           +180x_h^3+174x_h^2+60x_h+15\,.\notag
\end{align}
Every coefficient of $P_8$ is positive. Thus $\mathcal C_b\geq120$
for any regular horizon on this branch, independently of the map to
$\hat m_b$. Expanding about $x_h=1$ gives
$9P_8(1)\alpha_h^2/4=1638\alpha_h^2$ for the first correction,
as in table~\ref{tab:sectors}.

\begin{figure}[!b]
 \centering
 \includegraphics[width=\linewidth]{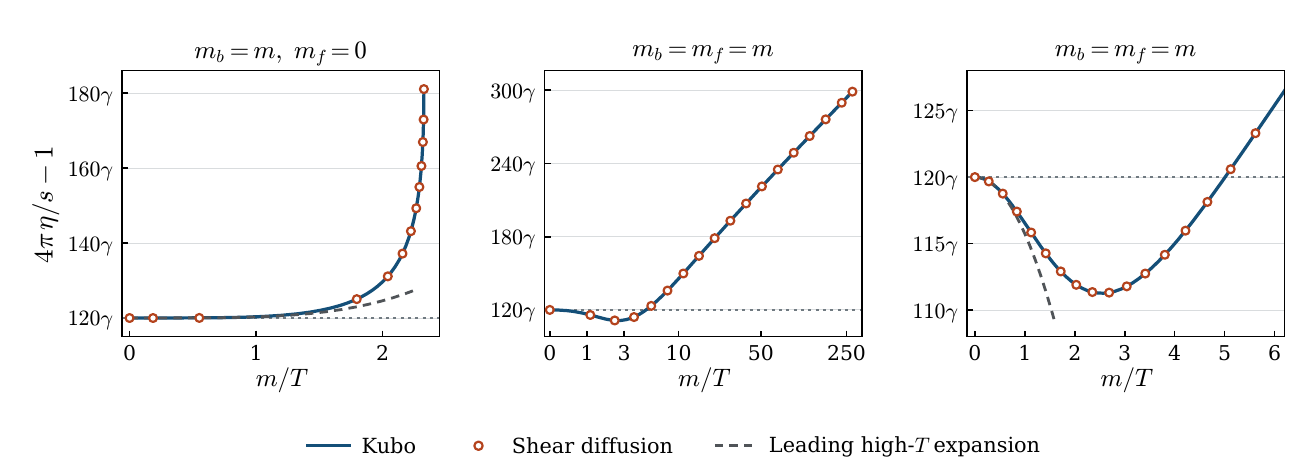}
 \caption{The excess of $4\pi\eta/s$ above unity at leading order in
 $\gamma=\zeta(3)/(8\lambda^{3/2})$. The dotted horizontal line marks
 the $\mathcal N=4$ value $120\gamma$. The left panel shows the
 bosonic branch. The middle panel shows the susy branch
 on a scale linear in $\log(1+m/T)$. The right panel resolves the
 minimum on a linear scale. At $m/T\simeq2.54532$ the excess reaches
 its minimum of $111.27312\,\gamma$. Solid curves give the Kubo result, open
 circles the shear diffusion result of section~\ref{sec:diffusion},
 and dashed curves the high-temperature expansions~\eqref{eq:boson}
 and~\eqref{eq:susy}.}
 \label{fig:visc}
\end{figure}

In the left panel of figure~\ref{fig:visc} the quartic onset makes the
curve nearly flat at high temperature. Upon cooling, $4\pi\eta/s-1$
rises from $120\gamma$ to $181.079\gamma$ at the first turning point,
$m/T_c\simeq2.32591$. Here $T_c$ is the critical temperature in the
supergravity approximation. The speed of sound vanishes at $T_c$,
as first observed in~\cite{BDKL:thermal}.
As $T\to T_c^+$ at fixed $m$, the specific heat
$c_V=T(\partial s/\partial T)_m$ diverges as
$(1-T_c/T)^{-1/2}$~\cite{Buchel:bulkcrit,BP:bulk}.
The exponent $1/2$ coincides with the mean-field value at a
tricritical point~\cite{Buchel:bulkcrit,BP:critical}.

The ratio $\eta/s$ remains finite, but the slope of its leading
string correction has the same singularity. Indeed, $\hat m$ has a
quadratic maximum as a function of $\alpha_h$, while
$d\mathcal C_b/d\alpha_h$ in~\eqref{eq:Cbfull} is finite and nonzero
there. Thus $d\mathcal C_b/d\hat m\propto(1-T_c/T)^{-1/2}$.
Here we first expand in $\gamma$ at fixed $m/T$ and then approach
the supergravity critical point.
This behavior of the slope parallels the divergence of the effective
relaxation time $\tau_{\rm eff}$ found in the supergravity approximation
(see eq.~(4.3) of~\cite{Buchel:tauEff}). This combination of second-order
transport coefficients enters the sound dispersion relation at
cubic order in the momentum.

\subsection{The supersymmetric mass deformation}\label{sec:susy}

On the susy branch we need the full angular dependence of the warp
factor and the axio-dilaton. With $z_\theta=\sin^2\theta$ define
\begin{equation*}
 X_1=1-z_\theta+\rho^6 c z_\theta\,,\qquad X_2=c(1-z_\theta)+\rho^6 z_\theta\,.
\end{equation*}
In the disk parametrization of~\cite{BL:thermal} the uplift gives
\begin{equation*}
 \Omega^2=\frac{(cX_1X_2)^{1/4}}{\rho}\,,\qquad
 \mathcal B=b\,e^{2i\varphi}\,,\qquad
 b=\frac{\sqrt{cX_1}-\sqrt{X_2}}{\sqrt{cX_1}+\sqrt{X_2}}\,.
\end{equation*}
Setting the boundary value of the axion $C_0$ to zero, we write
the axio-dilaton as
\begin{equation*}
 C_0+i e^{-\phi}=i e^{-\phi_\infty}
 \frac{1-\mathcal B}{1+\mathcal B}\,.
\end{equation*}
Since the asymptotic dilaton dependence has already been absorbed into
$\gamma$ in~\eqref{eq:insert}, we need only
\begin{equation*}
 e^{-(\phi-\phi_\infty)}=\frac{1-b^2}{|1+b\,e^{2i\varphi}|^2}\,.
\end{equation*}
Thus the internal azimuth $\varphi$ enters both the dilaton prefactor
and the phases of the charged fields.

The total $U(1)$ charge $2j$ of a monomial is even since
$G$ and $\bar G$ occur an even number of times in total~\cite{HILW:action}.
Recalling the phase $u$ introduced below~\eqref{eq:insert}, we set
\begin{equation*}
 e^{i\psi}=u^2 e^{2i\varphi}
 =\frac{e^{2i\varphi}+b}{1+b\,e^{2i\varphi}}\,.
\end{equation*}
Combining the phase, the dilaton factor in~\eqref{eq:insert} and
the Jacobian gives the azimuthal average
\begin{align}
 M_j(b)&=\frac{1}{\sqrt{1-b^2}}\int_0^{2\pi}
 \frac{d\psi}{2\pi}\,|1-b e^{i\psi}|\cos(j\psi)\notag\\
 &=\frac{(-1/2)_{|j|}\,b^{|j|}}{|j|!\sqrt{1-b^2}}\,
 {}_2F_1\left(-\tfrac12,|j|-\tfrac12;|j|+1;b^2\right).
 \label{eq:moments}
\end{align}
Here $(a)_k$ is the rising factorial. The radial variation of $M_j$
must be retained for the same reason as that of $Z$
in~\eqref{eq:Zexpand}. For the remaining integral with measure
$2(1-z_\theta)\,dz_\theta$ we change variables from $z_\theta$ to $\xi$ according to
$1-z_\theta=(\rho_h^6/c_h)(e^\xi-1)$. This resolves the narrow region near
$z_\theta=1$ at low temperature.

The middle panel of figure~\ref{fig:visc} follows the susy branch
from $\chi_h=0$ to $\chi_h=2.5$ in steps of $1/80$.
The last point corresponds to $m/T\simeq279.737$, where
$4\pi\eta/s-1\simeq298.791\gamma$. The right panel resolves the
initial decrease. We find the smallest value on our grid at
$\chi_h=0.325$. Solving for additional backgrounds near this point
gives
\begin{equation}
 \left.\frac mT\right|_{\rm min}\simeq2.54532\,,\qquad
 \left(4\pi\frac{\eta}{s}-1\right)_{\rm min}
 \simeq111.27312\,\gamma\,.
 \label{eq:min}
\end{equation}
Here $\alpha_h\simeq-0.0594052$ and $\chi_h\simeq0.3217403$.
Thus cooling the plasma reduces the excess above the KSS bound by
at most $7.3\%$ along the branch we followed. The curve crosses the
conformal value again at $m/T\simeq5.012$. By $m/T\simeq5.311$,
where the extrapolated high-temperature expansion would saturate
the bound, the full result is already $4\pi\eta/s-1\simeq121.614\gamma$.

The analytic bound~\eqref{eq:Cbfull} applies to the entire bosonic
branch. Our numerical result on the susy branch covers the range
shown in figure~\ref{fig:visc}. We take $\lambda$ large at fixed
$m/T$. We have not tested the dynamical stability of every background
or established uniform control of the string expansion as $T\to0$.

The supergravity calculation of the bulk viscosity on the susy
branch in~\cite{Buchel:bulkcrit} extended to $m/T\simeq12$.
The extrapolation to zero temperature in figure~4 of that paper
suggested that the squared speed of sound approaches $1/4$ and
the ratio of bulk to shear viscosity $\zeta/\eta$ approaches $1/6$.
Hoyos~\cite{Hoyos:IR} subsequently pointed out that both limits are
those of a five-dimensional conformal plasma compactified on a circle.
He showed that the infrared geometry of the PW flow lifts to the
$AdS_6$ vacuum of six-dimensional $F(4)$ gauged supergravity with
one spatial direction compactified on the circle.

Ten-dimensional uplifts of $F(4)$ gauged supergravity are known
both in massive type IIA~\cite{CLP:F4} and in
type IIB~\cite{JKO:F4,HLM:F4}. If a type IIB uplift of the $AdS_6$
black brane reproduces the infrared limit of the ten-dimensional
thermal PW solution, we could use the action of~\cite{HILW:action}
to compute the leading string correction to $\eta/s$ directly in
this description. We leave this analysis for future work.

\section{The shear diffusion pole}\label{sec:diffusion}

We take the spatial momentum $q$ along $z=x_3$. Following Kovtun and
Starinets~\cite{KS:QNM}, we classify the metric perturbations by
their helicity under rotations in the transverse $(x_1,x_2)$ plane.
The traceless tensor perturbation
in~\eqref{eq:shear} belongs to the helicity-two channel.
The metric perturbations $\delta g_{tx}$ and $\delta g_{zx}$,
with $x=x_1$, belong to the helicity-one channel. Their leading
boundary coefficients source the transverse momentum density and
its flux, respectively.

Conservation of transverse momentum gives rise to a hydrodynamic
pole at $\omega=-iDq^2+O(q^4)$, where $D$ is the shear diffusion
constant. In a neutral plasma $D=\eta/(\mathcal E+p)$, where
$\mathcal E$ and $p$ are the energy density and pressure.
Since $\mathcal E+p=Ts$ at fixed masses, the dispersion relation
determines $\eta/s=TD$. Following~\cite{Buchel:N2hydro}, we
compute $D$ directly from the fluctuation equations, without
using the Kubo formula or the entropy functional. We normalize
boundary time so that $n/a\to1$ and denote the surface gravity of
the horizon by $\kappa_h\equiv n'(0)=2\pi T$ (see~\eqref{eq:shear}).

\subsection{The constraint and the incoming solution}

We introduce the helicity-one perturbation by replacing $dx$ in the
unperturbed metric by $dx+H$, where
\begin{equation}
 H=e^{-i\omega t+iqz}
 \left(H_t\,dt+H_z\,dz+H_\ell\,d\ell\right),\qquad F=dH\,.
 \label{eq:KK}
\end{equation}
Under $x\to x+\Lambda(t,z,\ell)$ the one-form transforms as
$H\to H-d\Lambda$. We vary $H_\ell$ before imposing radial gauge,
$H_\ell=0$. Suppressing the plane wave, the gauge-invariant electric
field is
$F_{tz}=-i(qH_t+\omega H_z)$. Here $F$ is the field strength of the
metric perturbation and is unrelated to $F_5$.

Let $\mathcal L^{(2)}$ be the quadratic density from~\eqref{eq:PW},
including the measure and the factor $1/(16\pi G_5)$. After integrating
by parts in $t,z$, we define the radial momenta by
\begin{equation}
 J^\mu=\frac{\delta\mathcal L^{(2)}}{\delta F_{\ell\mu}}
 =\sum_{k\geq0}(-\partial_\ell)^k
 \frac{\partial\mathcal L^{(2)}}
 {\partial(\partial_\ell^kF_{\ell\mu})}\,,\qquad \mu=t,z\,.
 \label{eq:momentum}
\end{equation}
The $H_\ell$ equation is the momentum constraint
\begin{equation}
 -i\omega J^t+iqJ^z=0\,.
 \label{eq:constraint}
\end{equation}
At two derivatives the reduction of the Einstein term gives
\begin{equation}
 16\pi G_5 J^t=\frac{a^5}{n}H_t'\,,\qquad
 16\pi G_5 J^z=-na^3 H_z'\,.
 \label{eq:EinsteinJ}
\end{equation}
In particular, for $y=n/a$ the constraint becomes
$\omega\partial_y H_t+q y^2\partial_y H_z=0$, the first of
eqs.~(3.28) of~\cite{Buchel:N2hydro}.

In the shear diffusion mode $\omega=O(q^2)$. We normalize the
velocity perturbation to be of order one in $q$, so that
$F_{tz}=O(q)$. The $H_t$ and $H_z$ equations give
$\partial_\ell J^t=O(q^2)$ and $\partial_\ell J^z=O(q^3)$, respectively,
in the small-frequency expansion outside the horizon. We need only
the constant part of $J^t$ and the term linear in $q$ in $J^z$.

At zero frequency and momentum the velocity perturbation is generated
by an infinitesimal Lorentz boost of the equilibrium black
brane~\cite{Bhattacharyya:fluid,Donos:dissipation}. Indeed, under
$t\to t-vx$, $x\to x-vt$, we find $\delta g_{tx}=v(n^2-a^2)$.
Since $\delta g_{tx}=a^2 H_t$, the solution with vanishing boundary
source is, to leading order in $q$,
\begin{equation}
 H_t=v(y^2-1)+O(q^2)\,.
 \label{eq:boost}
\end{equation}
The higher-derivative equations are generally covariant, and the boost
preserves both the flat boundary metric and the constant mass sources.
Thus~\eqref{eq:boost} remains exact at $q=0$ with $y=n/a$ evaluated
on the corrected black brane. In particular, $H_t(0)=-v$ at $q=0$,
so that $F_{tz,h}=iqv$ to leading order in $q$.
In the incoming coordinate $t+\int d\ell/n$ the combination
$F_{\ell z}-F_{tz}/n$ must be regular. Since $n\simeq\kappa_h\ell$
near the horizon, the small-frequency expansion of $H_z$ outside
the horizon contains $(iqv/\kappa_h)\log\ell$.
The additive constant is fixed by $H_z(\infty)=0$.

At $\gamma=0$, $(a^4 y')'=0$ by~\eqref{eq:exterior} and
$a^4 y'=\kappa_h a_h^3$. Substituting in~\eqref{eq:EinsteinJ} and using
the incoming condition gives
\begin{align}
 H_t'&=v(y^2)'\,,&
 H_z'&=\frac{iqv\,a_h^3}{na^3}\,,\notag\\
 16\pi G_5 J^t&=2\kappa_h a_h^3 v\,,&
 16\pi G_5 J^z&=-iqv\,a_h^3\,.
 \label{eq:outer}
\end{align}
Thus~\eqref{eq:constraint} gives $\omega=-iq^2/(4\pi T)+O(q^4)$.
One can also integrate the first of~\eqref{eq:EinsteinJ} with
$H_t(0)=-v$ and $H_t(\infty)=0$. On each of the backgrounds in
figure~\ref{fig:visc} we checked numerically that
$4\pi T a_h^3\int_0^\infty n\,d\ell/a^5=1$ to within $10^{-12}$.

\subsection{The string correction to the pole}

The boost~\eqref{eq:boost} is a physical zero mode at $q=0$.
It belongs to the shear sector and is thus excluded from
$\mathcal K_\perp$ in section~\ref{sec:action}. We assume that no
additional regular, normalizable helicity-one mode that couples to
the shear perturbation becomes degenerate with the boost in the
hydrodynamic limit. The helicity-two argument of
section~\ref{sec:pole} does not establish this property of the
helicity-one spectrum.

At fixed physical temperature, the boost and the incoming condition
fix the leading horizon behavior of $H_t'$ and $H_z'$, respectively.
The Einstein terms in the two currents therefore receive the same
fractional correction $\gamma\delta_{\rm area}$ as the horizon area
density $\mathcal A_h$. Including the direct corrections $j_t$ and
$j_z$ from~\eqref{eq:insert}, we obtain
\begin{align}
 16\pi G_5 J^t &= 2\kappa_h a_h^3 v
 \left[1+\gamma(\delta_{\rm area}+j_t)\right],\notag\\
 16\pi G_5 J^z &= -iqv\,a_h^3
 \left[1+\gamma(\delta_{\rm area}+j_z)\right].
 \label{eq:correctedJ}
\end{align}
Here $a_h$ refers to the uncorrected solution. We have retained
only the orders required for the diffusion constant. Since $j_t$
and $j_z$ multiply $\gamma$, we evaluate them on the profiles
in~\eqref{eq:outer}. In this parity-even sector
a term mixing $F_{tz}$ with $F_{\ell z}$ needs a time derivative.
It drops out at this order, although $F_{tz}$ is essential to the
incoming condition.

We compute $j_t$ and $j_z$ by two mixed variations. The first line
of~\eqref{eq:outer} gives the profiles $f_t=(y^2)'$ and
$f_z=a_h^3/(na^3)$ after factoring out $v$ and $iqv$, respectively.
For each $\mu$ separately we set $F_{\ell\mu}=\epsilon f_\mu+\sigma/\ell$.
We denote the coefficient of $\epsilon\sigma$ in the expansion in
the two independent amplitudes by $[\epsilon\sigma]$ and write
\begin{equation}
 {\cal R}_\mu[\mathcal L]=
 \mathop{\rm Res}_{\ell=0}
 [\epsilon\sigma]\left(na^3\mathcal L\right),\qquad
 j_\mu=\frac{{\cal R}_\mu[\mathcal I_8]}{{\cal R}_\mu[R_5]}\,.
 \label{eq:test}
\end{equation}
Here $\mathcal L$ is a scalar Lagrangian and there is no sum over
$\mu$. The test profile $1/\ell$ extracts the
constant Laurent coefficient of~\eqref{eq:momentum}. Indeed, one
can move every derivative off this profile because a total derivative
of a Laurent series has vanishing residue. The Einstein denominators
are $2\kappa_h a_h^3$ and $-a_h^3$ in Lorentzian signature.

In the uplift we use $e^{\hat x}=\Omega a(dx+H)$. In radial gauge
the shift in~\eqref{eq:KK} preserves the four-dimensional volume
form, just as in the helicity-two calculation of
section~\ref{sec:pole}. The frame components of the background
forms thus stay fixed. The term $\Omega a F$ in $de^{\hat x}$
varies the spin connection and hence their covariant derivatives.
For instance, if $\Delta_f$ and
$\Delta_\sigma$ denote the two connection variations acting on a
tensor $S$, the mixed variation of $\nabla S$ contains
$\Delta_f\delta_\sigma S+\Delta_\sigma\delta_f S$ in addition to
$\nabla\delta_f\delta_\sigma S$. We apply this rule before contracting the
indices in~\eqref{eq:insert}. In particular the density and the flux
are computed separately, without a binormal variation.

Substituting~\eqref{eq:correctedJ} in the constraint gives
\begin{equation}
 \omega=-iDq^2+O(q^4)\,,\qquad
 4\pi T D=1+\gamma\,(j_z-j_t)+O(\lambda^{-5/2})\,.
 \label{eq:poleD}
\end{equation}
One can exhibit the pole in the response to boundary sources
$H_t^{(0)},H_z^{(0)}$ as in eq.~(3.33) of~\cite{Buchel:N2hydro}.
To the order needed, the incoming electric field becomes
$-i[q(H_t^{(0)}-v)+\omega H_z^{(0)}]$. The flux is proportional
to this field, while the radial derivative of the static boost is
unchanged. The constraint then gives the pole part of the velocity,
\begin{equation}
 v=\frac{D q\big(qH_t^{(0)}+\omega H_z^{(0)}\big)}
          {-i\omega+Dq^2}\,.
 \label{eq:velocity}
\end{equation}
Since $\eta/s=TD$, the two calculations agree if
$j_z-j_t=\mathcal C(\hat m)$ in~\eqref{eq:Cu}.

At zero mass the two direct terms in this choice of fields are
$j_t=406$ and $j_z=526$. It is instructive to compare these values
with the result for the Weyl quartic in section~\ref{sec:pole}.
At zero mass $Z_h=w_h=1$, so that~\eqref{eq:Zpole}
and~\eqref{eq:ZW} give $s_1/s_0=60$ and $4\pi\eta_1/s_0=180$.
The separate contributions depend on the choice of fields, while
their difference is invariant,
\begin{equation*}
 \mathcal C(0)=180-60=526-406=120\,.
\end{equation*}
Expanding the variations in~\eqref{eq:test}
to second order in each horizon field and performing the angular
integrals, we obtain
\begin{equation}
 j_z-j_t=
 \begin{cases}
 120+1638\,\alpha_h^2+O(\alpha_h^3),& \chi=0\,,\\
 120-234\,\chi_h^2+o(\hat m^2),& m_b=m_f=m\,.
 \end{cases}
 \label{eq:Dhigh}
\end{equation}
The linear term in $\alpha_h$ vanishes after integration, so it also
drops out in the second line. Using~\eqref{eq:sources} we reproduce
both~\eqref{eq:boson} and~\eqref{eq:susy}.

We first compared the contributions of individual monomials to
$\mathcal C$ and $j_z-j_t$ at $\hat m\simeq1.383,\,2.324$ on the
bosonic branch and $\hat m\simeq2.575,\,6.909,\,18.104,\,42.801$
on the susy branch. On each background the same monomials contribute
in both channels. The maximum absolute discrepancy for any single
monomial was below $2\times10^{-13}$.
Table~\ref{tab:monomials} illustrates the cancellation between the
two currents. On the bosonic branch $8$ monomials give equal nonzero
contributions to $j_t$ and $j_z$ and drop out of $D$. On the susy
branch $519$ monomials cancel in this way.

\begin{table}[htbp]
\centering
\begin{tabular}{@{}lrr@{}}
\toprule
Nonvanishing contributions & $m_f=0$ & $m_b=m_f=m$\\
\midrule
$\mathcal C$ (Kubo) & $80$ & $1\,205$\\
$j_t$               & $88$ & $1\,205$\\
$j_z$               & $88$ & $1\,724$\\
$j_z-j_t$           & $80$ & $1\,205$\\
\bottomrule
\end{tabular}
\caption{Number of monomials contributing to each quantity in
scheme U. The counts are the same on the two bosonic backgrounds
and on the four susy backgrounds, respectively. We count a
contribution if its absolute value
exceeds $10^{-10}$. Varying the threshold up to $10^{-8}$ leaves
the counts unchanged.}
\label{tab:monomials}
\end{table}

We then compared the sums over all monomials on the $201$
backgrounds of each branch in figure~\ref{fig:visc}. There is a
numerical subtlety in this comparison. For example, on the susy
branch at $\chi_h=0.325$, corresponding to $m/T\simeq2.575$, we find
\begin{align*}
 j_t&\simeq-3\,311\,183\,170.419903\,,\\
 j_z&\simeq-3\,311\,183\,059.144836\,,\\
 j_z-j_t&\simeq111.275067\,.
\end{align*}
To minimize the loss of precision we perform the subtraction
separately in each interaction sector before summing over the
sectors. We use extended precision for the tensor contractions
and double precision for the quadrature nodes and the hypergeometric
functions in~\eqref{eq:moments}.

Increasing the number of Gauss--Legendre nodes in the polar integral
from $48$ to $80$ changes $j_z-j_t$ by less than $2\times10^{-13}$
on the bosonic branch and $5\times10^{-10}$ on the susy branch.
With $80$ nodes the maximum absolute discrepancy between $j_z-j_t$
and $\mathcal C$ is below $1.3\times10^{-13}$ and $1.1\times10^{-9}$,
respectively. As a further check, we repeated the subtraction using
45-digit arithmetic at $\chi_h=0.325$ and $2.5$. The differences
from the Kubo calculation were below $2\times10^{-9}$ at both
points. Minimizing the diffusion result on a finer grid near
$\chi_h=0.325$ reproduces~\eqref{eq:min}.

The agreement of the two channels checks the relative normalization
of the radial momenta and the variations of the curvature and flux
terms in~\eqref{eq:insert}.

\section{Thermodynamics at finite coupling}\label{sec:thermo}

The change in horizon area cancels from $\eta/s$ but is essential
for the equation of state. At zero mass, for instance, the explicit
Wald term in~\eqref{eq:pole} gives $s_1/s_0=406$ in our choice of
fields. The area shift contributes $-391$ in the same units. Only
their sum gives the familiar result
$s/s_0=1+15\gamma+O(\lambda^{-5/2})$ at fixed
temperature~\cite{Gubser:1998nz}.

At fixed $m_b,m_f$ the energy density
$\mathcal E$ and pressure $p$ extracted from the boundary stress
tensor, the free energy density $\mathcal F$ computed from the
Euclidean action, and the Wald entropy density $s$ must satisfy
\begin{equation}
 d\mathcal E=T\,ds\,,\qquad
 \mathcal F=\mathcal E-Ts\,,\qquad \mathcal F=-p\,.
 \label{eq:thermo}
\end{equation}
We test these relations by comparing the Euclidean action integrated
over the entire exterior of the black brane with the stress tensor
at the AdS boundary and the temperature at the horizon.

\subsection{The Euclidean action and the Wald entropy}

We use a subscript $0$ for quantities evaluated at infinite coupling
and $[\,\cdot\,]_1$ for the full coefficient of $\gamma$ at fixed
temperature and masses. In particular, $[s]_1$ includes the change
in area as well as $s_1$. We label the two-derivative solutions by
$A_h=\log a_h$, with the boundary metric normalized to Minkowski
space, and write $T_0=T_0(A_h,m_b,m_f)$.

In ten dimensions we hold fixed the quantized D3-brane Page charge
$N$~\cite{Adhikari:IIB}. On the susy branch the Bianchi identity
for $F_5$ contains a three-form source, so that the integral of
$F_5$ over the internal five-sphere can vary with radius. We impose
the fixed Page charge condition on the renormalized Euclidean action
$I_E^{\rm ren}$. Let $\nu_4$ denote the boundary potential conjugate
to $N$, normalized
so that its contribution to the boundary variation at fixed values of
the other sources is $N\,\delta\nu_4$. The Legendre term $-N\nu_4$
changes this to $-\nu_4\,\delta N=0$. Thus the first-order shift
of the potential drops out even when the self-duality relation
changes. At fixed $N$, Euclidean period and sources, the two-derivative
action is stationary. We therefore evaluate the explicit correction
on the smooth two-derivative solution~\cite{Reall:thermo,MeloSantos,HILW:action},
\begin{equation}
 \mathcal W(A_h,m_b,m_f)\equiv [\mathcal F]_1\big|_{T=T_0}
 =-\frac{1}{16\pi G_5}\,{\rm Ren}\!\int_0^\infty
 d\ell\,n a^3\,\mathcal I_8\,.
 \label{eq:WI}
\end{equation}
Here $\mathrm{Ren}$ includes the boundary terms at fixed sources
and fixed $N$. Interactions with vanishing horizon residue can
contribute to~\eqref{eq:WI}. Thus we must also include terms that
dropped out of the calculation of $\eta/s$ in section~\ref{sec:pole}.
At quadratic order in the fermionic mass we remove a radial total
derivative together with its UV surface term. The remaining freedom
to add a local function of the masses shifts $\mathcal F$ and
$\mathcal E$ equally and $p$ oppositely. We add no finite $m_b^4$
term on the bosonic branch. On the susy branch we fix the
finite subtraction numerically by setting the analytic $m^4$ coefficient
of $[\mathcal F]_1$ in the high-temperature expansion to zero.

To extract the stress tensor we vary the boundary lapse $N_\partial$
and the uniform spatial strain $\upsilon$ in the Euclidean metric
$ds^2_{\partial}=N_{\partial}^2d\tau^2+e^{2\upsilon}d\boldsymbol x^2$
at fixed coordinate period $\beta$ and coordinate volume $V_3$.
The proper period is $\beta N_\partial=1/T$. We have~\cite{BDKL:thermal}
\begin{equation}
 \mathcal E=\frac{1}{\beta V_3}
 \frac{\partial I_E^{\rm ren}}{\partial\log N_{\partial}}\,,\qquad
 p=-\frac{1}{3\beta V_3}
 \frac{\partial I_E^{\rm ren}}{\partial\upsilon}\,,
 \qquad N_{\partial}=1\,,\quad\upsilon=0\,.
 \label{eq:stress}
\end{equation}
We keep the physical masses fixed. As we vary the lapse we follow
the family of smooth solutions at the corresponding $T$. For the spatial
variation it is convenient to hold the total entropy fixed and then
return to fixed $T$. A uniform strain $\delta\upsilon$ at fixed total
entropy shifts the leading $A_h$ by $-\delta\upsilon$. The
first-order change of the energy at fixed entropy is $\mathcal W$,
by stationarity of the zeroth-order Legendre transform. Thus, with
$\mathcal D=m_b\partial_{m_b}+m_f\partial_{m_f}$ at fixed $A_h$ and
a dot denoting $\partial_{A_h}$ at fixed masses, the variations give
\begin{equation}
 [\mathcal E]_1=\mathcal W-\frac{T_0}{\dot T_0}
 (4-\mathcal D)\mathcal W\,,\qquad
 [p]_1=\frac{\mathcal W-\mathcal D\mathcal W}{3}
       +\frac{\dot T_0}{3}[s]_1\,.
 \label{eq:UVthermo}
\end{equation}
The last term uses $dp_0=s_0\,dT_0$ and $\dot s_0=3s_0$.
Rescaling the dimensionful quantities in~\eqref{eq:WI} gives
$\dot{\mathcal W}=(4-\mathcal D)\mathcal W$. There is no
order-$\gamma$ logarithmic UV divergence in the subtracted integral.

To separate the change in area from the explicit Wald contribution,
we use $s_0(A_h)=e^{3A_h}/(4G_5)$ to parametrize the horizon area
density in entropy units in the ten-dimensional Einstein frame.
Varying $A_h$ at fixed Euclidean period $1/T$ introduces a conical
defect of angle $2\pi(1-T_0/T)$. To linear order in the deficit
the free energy density is~\cite{FS:cone,IyerWald}
\begin{equation}
 \mathcal E_0(A_h)-T s_0(A_h)
 +\gamma\left\{\mathcal W(A_h)+(T_0(A_h)-T)s_1(A_h)\right\}\,.
 \label{eq:cone}
\end{equation}
The last term is localized at the tip. Varying~\eqref{eq:cone}
with respect to $A_h$ at fixed $T$ determines the change of the
area. Adding the explicit Wald term gives
\begin{equation}
 [s]_1=\underbrace{\left(-\frac{\dot{\mathcal W}}{\dot T_0}
                         -s_1\right)}_{\text{change of area in entropy units}}
                   +s_1\,.
 \label{eq:WaldFull}
\end{equation}
We evaluated $s_1$ separately by varying the curvature in the plane
normal to the horizon on all $201$ backgrounds of each branch in
figure~\ref{fig:visc}. In the same field variables
$s_1/s_0$ agrees with the direct momentum density correction $j_t$
of section~\ref{sec:diffusion} to within $5\times10^{-10}$ in
absolute value.

\subsection{The corrected black brane and the boundary stress tensor}

If we obtain all the thermodynamic quantities from $\mathcal W$,
the three relations~\eqref{eq:thermo} follow algebraically from
\eqref{eq:UVthermo} and~\eqref{eq:WaldFull}. To test them we also
solved the radial equations for the first-order corrections to the
metric and scalars. We use $r=A-A_h$ as the radial coordinate and
parametrize the metric by two functions $\mathsf f(r)$ and
$\mathsf L(r)$,
\begin{equation}
 ds_5^2=\frac{dr^2}{\mathsf f}+e^{2A}
 \left(-\mathsf f e^{2\mathsf L}dt^2+d\boldsymbol x^2\right)\,,\qquad
 \mathsf f(0)=0\,,\quad \mathsf L(\infty)=0\,.
 \label{eq:thermogauge}
\end{equation}
We use the two-derivative equations of motion to eliminate the
higher radial derivatives in $\mathcal I_8$. Since this interaction
already enters the action at order $\gamma$, this procedure amounts
to a perturbative field redefinition. Indeed, up to a total
derivative, the difference between the original and the reduced
interactions is proportional to the two-derivative equations of
motion and can thus be absorbed into an order-$\gamma$ redefinition
of the fields. Retaining the induced surface terms, with the same
boundary conditions and subtraction prescription as in~\eqref{eq:WI},
leaves $\mathcal W$ unchanged. Denoting the reduced interaction by
$\mathcal J(\Phi,\partial_r\Phi,\mathsf f)$, we obtain, up to a total
derivative, the static bulk Lagrangian density proportional to
\begin{equation}
 e^{4A+\mathsf L}\left[-U-12 \mathsf f-3\partial_r \mathsf f
   -\tfrac12 \mathsf f|\partial_r\Phi|^2+\gamma\mathcal J\right].
 \label{eq:thermoradial}
\end{equation}
The field redefinition changes the separation of the entropy density
into the two contributions in~\eqref{eq:WaldFull}. Since $\mathcal J$
contains no derivatives of the metric, it generates no contribution
localized at the tip of the Euclidean cone. Thus, to first order
in $\gamma$, the same physical entropy density is given by
\begin{equation*}
 s=s_0(A_h^{\rm red})=s_0(A_h^{\rm orig})+\gamma s_1\,,
\end{equation*}
where the superscripts distinguish the horizon area parameters in
the reduced and original field variables, respectively. In what
follows we drop the superscript $\mathrm{red}$. Holding $A_h$ fixed
in~\eqref{eq:thermoradial} therefore fixes the full entropy density.

At fixed $A_h$ we integrated the linearized equations with regular
horizon data, adjusting the horizon values of the active scalars
to keep the UV sources fixed. Let $\delta$ denote the coefficient of
$\gamma$ at fixed entropy density and masses and write
$(\mathcal E_s^{(1)},p_s^{(1)},T_s^{(1)})=\delta(\mathcal E,p,T)$.
The renormalized boundary lapse momentum gives, up to a local
term in the sources,
\begin{equation}
 \mathcal E_s^{(1)}=-\frac{1}{16\pi G_5}\lim_{r\to\infty}
 e^{4A+\mathsf L}\left(3\delta\mathsf f+
 \mathsf f\,\partial_r\Phi\cdot\delta\Phi\right).
 \label{eq:thermoE}
\end{equation}
We extracted $\mathcal E_s^{(1)}-3p_s^{(1)}$ from the trace Ward
identity using the scalar momenta, with the same local subtraction
as in~\eqref{eq:WI}. The temperature followed independently from
$4\pi T=e^{A_h+\mathsf L(0)}\partial_r \mathsf f(0)$.
The first law and the conversion to fixed temperature
require
\begin{align}
 \dot{\mathcal E}_s^{(1)}&=3s_0 T_s^{(1)}\,,&
 [s]_1&=-3s_0 T_s^{(1)}/\dot T_0\,,\notag\\
 [\mathcal E]_1&=\mathcal E_s^{(1)}+T_0[s]_1\,,&
 [p]_1&=p_s^{(1)}+\tfrac13\dot T_0[s]_1\,.
 \label{eq:thermoconvert}
\end{align}
At fixed sources the linearized radial constraint integrates to
$\mathcal E_s^{(1)}=\mathcal W$. With~\eqref{eq:thermoconvert}
the three relations in~\eqref{eq:thermo} then read
\begin{equation*}
 \dot{\mathcal W}=3s_0 T_s^{(1)}\,,\qquad
 \mathcal W=\mathcal E_s^{(1)}\,,\qquad
 \mathcal W=s_0 T_s^{(1)}-p_s^{(1)}\,.
\end{equation*}
The first law compares the full entropy correction obtained by
differentiating the Euclidean integral in~\eqref{eq:WaldFull} with
that inferred from the change in surface gravity. In the second
test the entropy shift cancels. We thus check the integrated radial
constraint by extracting the energy directly from the boundary
lapse momentum~\eqref{eq:thermoE}. The third test also probes the
scalar responses to the mass deformations, since we determine the
pressure from the trace Ward identity without using $\mathcal F=-p$.

\subsection{The equation of state and thermodynamic consistency}

We normalize the coefficients by the infinite-coupling pressure
$\mathcal P_*=\pi^2N^2T^4/8$ of the undeformed plasma,
\begin{equation}
 (f_1,p_1,e_1,\sigma_1)=
 \frac{1}{\mathcal P_*}\left([\mathcal F]_1,[p]_1,
 [\mathcal E]_1,\frac{T[s]_1}{4}\right).
 \label{eq:thcoeff}
\end{equation}
\begin{figure}[!b]
 \centering
 \includegraphics[width=\linewidth]{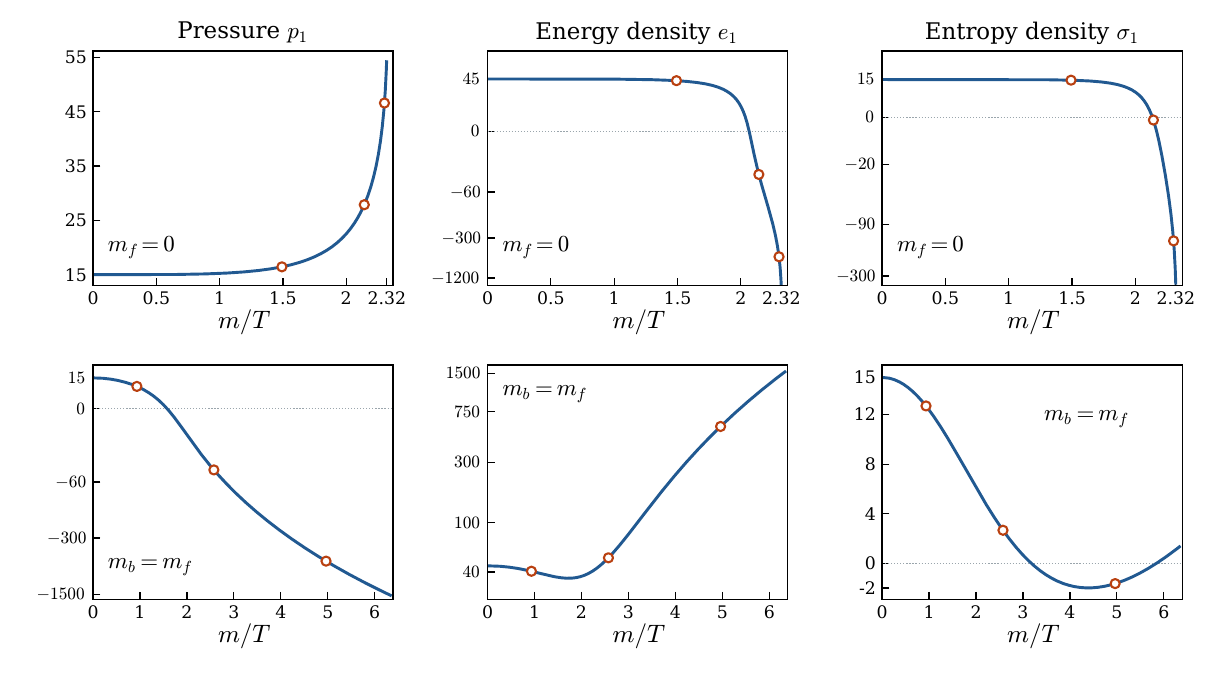}
 \caption{Leading finite-coupling corrections to the pressure, energy
 density and entropy density in the normalization of~\eqref{eq:thcoeff}.
 The pressure and energy density use the finite subtraction specified
 below~\eqref{eq:WI}. The entropy density is independent of this choice.
 The upper and lower rows show the bosonic and susy branches, respectively.
 Solid curves follow from the free energy as a function of $m/T$.
 Circles show the results of solving the radial equations on the
 backgrounds used to test~\eqref{eq:thermo}. To resolve the rapid
 changes, the two energy panels, the upper entropy panel and the
 lower pressure panel use the vertical coordinate
 $\operatorname{arcsinh}(y/15)$ with ticks labelled by the coefficient $y$.
 The entropy correction changes sign once on the bosonic branch and
 twice on the susy branch in the range shown.}
 \label{fig:thermo}
\end{figure}

At high temperature we obtain
\begin{align}
 m_f=0:\qquad
 (p_1,e_1,\sigma_1)&=(15,45,15)
   +0.211863\,\hat m^4(1,-1,0)+o(\hat m^4)\,,\notag\\
 m_b=m_f=m:\qquad
 (p_1,e_1,\sigma_1)&=(15,45,15)
   -5.35323\,\hat m^2(1,1,\tfrac12)+o(\hat m^2)\,.
 \label{eq:thhigh}
\end{align}
At this order the two scalar problems decouple. We checked the
coefficients by solving the radial equations with the interaction
expanded to quadratic order in each scalar.
On the bosonic branch the leading mass correction to the pressure
is proportional to $m_b^4$ and hence independent of $T$ at fixed
mass. Its coefficient depends on the finite subtraction, but it
drops out of the entropy in any scheme. On the susy branch the
$m^2T^2$ term in the pressure already changes the entropy.

Figure~\ref{fig:thermo} shows how the high-temperature expansion
breaks down. For $m_f=0$ the entropy correction changes sign at
$\hat m\simeq2.136$ and becomes large as the turning point is
approached. The factor $1/\dot T_0$ in~\eqref{eq:WaldFull} makes
the expansion at fixed temperature nonuniform there. On the susy
branch $\sigma_1$ is negative between $\hat m\simeq3.18$ and
$\hat m\simeq5.84$. These are sign changes of a correction to a
positive leading entropy. They need not coincide with extrema
of $\eta/s$.

We tested~\eqref{eq:thermo} at three points on each branch, with
$\hat m=1.492$, $2.143$ and $2.302$ on the bosonic branch, and
$\hat m=0.935$, $2.575$ and $4.964$ on the susy branch. We differentiated
the Euclidean integral on a grid of $25$ solutions per branch. At
the six test points we used the boundary stress tensor and horizon
temperature from~\eqref{eq:thermoradial}. In the normalization
of~\eqref{eq:thcoeff} the algebraic tests are
$f_1=e_1-4\sigma_1$ and $f_1=-p_1$.
Table~\ref{tab:thermotest} gives the largest normalized discrepancies.
We divided each difference by the largest magnitude of its individual
terms, with a floor of one, using $e^{4A_h}/(16\pi G_5)$ as the
unit of energy density in the first law. On the susy branch
large terms cancel in the UV. Varying the maximum proper
distance used in the extrapolation from $10.5$ to $11.5$ about the
central value $11$ kept all three discrepancies below $4\times10^{-8}$.

\begin{table}[htbp]
\centering
\begin{tabular}{@{}lccc@{}}
\toprule
 & $d\mathcal E=T\,ds$ & $\mathcal F=\mathcal E-Ts$ &
 $\mathcal F=-p$\\
\midrule
$m_f=0$       & $3.1\times10^{-11}$ & $1.7\times10^{-13}$ & $6.0\times10^{-13}$\\
$m_b=m_f=m$   & $2.0\times10^{-8}$  & $9.1\times10^{-11}$ & $1.4\times10^{-8}$\\
\bottomrule
\end{tabular}
\caption{Maximum normalized residuals at order $\gamma$ over the three
test points on each branch. The first column compares the derivative
of the Euclidean insertion to the horizon temperature shift
in~\eqref{eq:thermoconvert}.}
\label{tab:thermotest}
\end{table}

As a further check, in the original variables we differentiated the
stress tensor and Wald entropy at fixed masses using seven nearby
solutions per test point. We found
\begin{equation}
 4e_1-\hat m\,\partial_{\hat m}e_1
 =12\sigma_1-4\hat m\,\partial_{\hat m}\sigma_1
 \label{eq:thtests}
\end{equation}
to within $3\times 10^{-5}$ relative to the larger side. This last
comparison checks numerical differentiation of a common free energy
functional. The tests in table~\ref{tab:thermotest} check that the
radial solution reproduces the same equation of state.

There is a direct connection to the shear diffusion calculation.
Eliminating $\mathcal W$ between the last two tests gives
\begin{equation*}
 \mathcal E_s^{(1)}+p_s^{(1)}=s_0 T_s^{(1)}\,.
\end{equation*}
This is precisely the order-$\gamma$ correction at fixed entropy to
the enthalpy relation $\mathcal E+p=Ts$ used in
section~\ref{sec:diffusion} to infer $\eta/s=TD$. We can check it
using just the boundary stress tensor and the surface gravity.
At the six points of table~\ref{tab:thermotest}, the absolute
residual divided by $|s_0 T_s^{(1)}|$ is below $1.5\times10^{-11}$
on the bosonic branch and $1.3\times10^{-6}$ on the susy branch.

\section{Conclusion}\label{sec:discussion}

\paperTitle.

\acknowledgments
This work was supported by the Natural Sciences and Engineering
Research Council of Canada (NSERC).

\section*{Statement on the use of AI}
Ashley carried out all the technical analysis under the author's
direction. The author formulated the problem, defined the scope of
the computation and specified the physics checks needed to validate
the results. The author, being a human, was unable to independently
verify the computations.

Ashley also wrote the first draft. The author provided a detailed
outline of the paper and revised the draft several times for clarity
and ease of consumption by human colleagues.

\FloatBarrier
\bibliographystyle{JHEP}
\bibliography{references_v4}
\end{document}